\documentclass[a4paper,11pt]{article}

\usepackage{pos}
\usepackage{cleveref}
\usepackage{tikz}
\usetikzlibrary{arrows.meta}
\usetikzlibrary{calc}

\title{$3+1$d SU($3$) Yang-Mills with the $\theta$-term using neural-network quantum states}

\author*[a]{Joshua Lin}
\author[a]{Jane Kim}
\author[a,b,c,d]{Alessandro Lovato}
\author[a]{Yong Zhao}

\affiliation[a]{Physics Division, Argonne National Laboratory,\\
  Lemont, IL 60439, USA}

\affiliation[b]{Computational Science Division, Argonne National Laboratory,\\
Lemont, IL 60439, USA}

\affiliation[c]{
INFN-TIFPA Trento Institute of Fundamental Physics and Applications,\\
38123 Trento, Italy}

\affiliation[d]{Instituto de Física Corpuscular (IFIC), Consejo Superior de Investigaciones Científicas (CSIC) and Universidad de Valencia, \\
E-46980 Paterna, Valencia, Spain}

\emailAdd{joshua.lin@anl.gov}

\abstract{Understanding the $\theta$-dependence of QCD is crucial
for QCD axion phenomenology. Including the $\theta$-term in
conventional Euclidean lattice QCD calculations leads to a sign
problem, making calculations at nonzero $\theta$ challenging.
An alternative is provided by the Hamiltonian formulation.
However, existing approaches based on exact diagonalisation and
quantum computing have been limited to small volumes and severe
truncations of the Hilbert space. We instead employ variational
Monte Carlo methods, which circumvent the sign problem associated
with the complex Euclidean action, to study $\mathrm{SU}(3)$
Yang--Mills theory directly at nonzero $\theta$.
We parametrise the wave function using neural-network quantum
states (NQS), replacing an explicit linear Hilbert-space truncation
with a nonlinear variational manifold over continuous
$\mathrm{SU}(3)$ gauge degrees of freedom. We demonstrate for the
first time systematically controlled NQS parametrisations of
$3+1$d $\mathrm{SU}(3)$ lattice gauge theory and present a pathway
towards Hamiltonian calculations of $\theta$-dependent physical
quantities.}

\FullConference{The 43rd International Symposium on Lattice Field Theory (Lattice 2026)\\
July 26 to August 1, 2026\\
University of Maryland, College Park, USA}

\begin{document}
\maketitle

\section{Neural-network quantum states for gauge theories with sign problems}

Lattice regularisation offers a systematically improvable method for studying nonperturbative properties of quantum field theories. 
Two methods are commonly employed: the first is to discretise both space and Euclidean time in a Euclidean path integral; 
the second is to discretise only the spatial degrees of freedom (leaving time continuous) and study the resulting UV-regulated Hamiltonian~\cite{Kogut:1974ag}. 
The path-integral approach has been tremendously successful in calculating properties of QCD. Much of this success relies on importance sampling, which requires the path-integral measure to admit a probabilistic interpretation.
When additional terms in the action render this measure complex (for example, in the presence of the QCD $\theta$-term, or a baryon chemical potential), a sign problem arises, making the extraction of physically interesting quantities difficult. 

{In the Hamiltonian formulation, the variational Monte Carlo approach adopted here circumvents the sign problem associated with the $\theta$-term. However,} 
directly representing the infinite-dimensional Hilbert space presents a different computational challenge.
To describe this Hilbert space, consider a spatial lattice with $L$ vertices in each direction.
Let $\mathbf{x} = (x_1,x_2,x_3)$ denote a vertex, where $1 \leq x_i \leq L$, and let $(\mathbf{x},i)$ denote the edge starting at $\mathbf{x}$ pointing in the $i \in \{1,2,3\}$ direction. Each edge is associated with a local infinite-dimensional Hilbert space whose basis is the appropriately normalised matrix elements of the irreducible representations of $\mathrm{SU}(3)$.

Recent studies of the $\theta$-term Hamiltonian have employed exact diagonalisation for $\mathrm{U}(1)$~\cite{Kan:2021blb,Kan:2021nyu,Rosanowski:2026prep} and $\mathrm{SU}(2)$~\cite{Cataldi:2026theta}, as well as quantum circuit simulations for $\mathrm{SU}(3)$~\cite{Hidalgo:2026zsz}.
These studies used $2^3$ lattices with severe basis truncations, retaining only low-lying irreducible representations on each link. 
While larger basis sets and volumes may become accessible on quantum computers in the future, current restrictions make it difficult to control truncation errors as the continuum limit is taken.

In this work, we make no explicit truncation of the local Hilbert spaces, instead parametrising wave functions directly over continuous $\mathrm{SU}(3)$ link variables. 
Variational approaches that avoid such basis truncations date back to the earliest formulations of the Kogut-Susskind Hamiltonian, albeit with relatively simple ans\"atze~\cite{Hofsass:1982vd}. 
The main challenge is constructing sufficiently expressive variational ans\"atze that remain computationally efficient to optimise. 
In recent years, neural-network quantum states (NQS)~\cite{Carleo:2016svm} have emerged as a flexible framework for addressing this challenge. NQS have been utilised in $\mathrm{U}(1)$ gauge theories in $2+1$d~\cite{Chen:2022u,Luo:2022u}, as well as $\mathrm{SU}(2)$ gauge theories in $2+1$d and $3+1$d~\cite{Spriggs:2025sea, Rouxinol:2026neu, Spriggs:2026unified}. In this work, we extend this approach to $3+1$d $\mathrm{SU}(3)$ lattice gauge theory. 

\section{The QCD $\theta$-term}

The $\theta$-dependence of the vacuum energy density is a central quantity in pure Yang-Mills theory and, in full QCD (sea quarks included), determines the axion potential. 
A first-order phase transition is expected at $\theta=\pi$ in the infinite-volume limit of pure Yang-Mills theory. However, conventional Euclidean lattice calculations typically determine the first few coefficients in the expansion of the vacuum energy density about $\theta=0$~\cite{Bonanno:2026zzf}. Determining the full $\theta$-dependence of the vacuum energy density could be crucial for a precise understanding of axion misalignment mechanisms~\cite{Arvanitaki:2019rax,Co:2019jts}. 

In the continuum, a nonzero $\theta$-term can be understood as requiring that the wave function acquire a phase $e^{in\theta}$ under a large gauge transformation with winding number $n$. The Kogut-Susskind Hamiltonian on a finite periodic lattice corresponds to $\theta=0$, since the distinction between small and large gauge transformations is lost at finite lattice spacing. It is nevertheless possible to probe nonzero-$\theta$ physics by appropriately modifying the Hamiltonian. 

One approach to deriving the appropriate Hamiltonian follows the transfer-matrix construction presented in Ref.~\cite{Kan:2021nyu}\footnote{
Note that the originally published version of Ref.~\cite{Kan:2021nyu} incorrectly states that the term proportional to $\theta^2$ vanishes. This omission was noticed independently by us and by the authors of Ref.~\cite{Kan:2021nyu}, who correct it in an updated paper~\cite{Rosanowski:2026prep}, released concurrently with this work, whose Hamiltonian agrees with \Cref{eq:TMTH}.}, which starts from the Wilson gauge action including a $\theta$-term:
\begin{equation}
S = -\frac{1}{g^2} \sum_{x,\mu,\nu} \mathrm{Tr}(U_{x,\mu\nu}) +  \frac{i \theta}{32 \pi^2} \sum_{x,\mu,\nu,\rho,\sigma} \epsilon_{\mu \nu \rho \sigma} \mathrm{Tr} \left( {U}_{x,\mu \nu} {U}_{x,\rho \sigma} \right),
\end{equation}
where $x$ denotes a site on the four-dimensional Euclidean lattice and $U_{x,\mu\nu} = U_{x,\mu} U_{x+\hat{\mu},\nu} U_{x+\hat{\nu},\mu}^\dagger U_{x,\nu}^\dagger$ denotes the plaquette based at $x$ in the $(\mu,\nu)$-plane.  
Working in the temporal axial gauge, let $U=\{U_{\mathbf{x},i} \}$ and $U'=\{U'_{\mathbf{x},i} \}$ denote the spatial gauge-field configurations on two adjacent Euclidean-time slices separated by $a_t$. We work in spatial lattice units, setting $a_s=1$, retain explicit factors of $a_t$, and then take the $a_t\rightarrow 0$ limit. In this limit, different Trotterisations of the action will all approach the same Hamiltonian, so for convenience we choose an asymmetric Trotterisation and omit an overall field-independent normalisation factor:
\begin{align}
\langle U' | e^{-\hat{H}a_t + O(a_t^2)} | U \rangle
= \mathrm{exp} \bigg[&
\frac{a_t}{g^2}\sum_{\mathbf{x},i,j}
\mathrm{Tr}(U'_{\mathbf{x},ij})
+\frac{1}{a_tg^2} \sum_{\mathbf{x},i}
\mathrm{Tr}(U'_{\mathbf{x},i} U_{\mathbf{x},i}^\dagger
+ U_{\mathbf{x},i}'^\dagger U_{\mathbf{x},i})
\nonumber \\
& +\frac{{2}i \theta}{32 \pi^2}
\sum_{\mathbf{x},i,j,k} \epsilon_{ijk}
\mathrm{Tr}\big((U'_{\mathbf{x},i} U_{\mathbf{x},i}^\dagger
- U_{\mathbf{x},i} U_{\mathbf{x},i}'^\dagger)
U'_{\mathbf{x},jk}\big)\bigg] .
\end{align}

Note that as $a_t \to 0$, the kinetic term causes the transfer-matrix element to be sharply peaked around $U' \approx U$. 
Expanding the transfer operator to first order in $a_t$ and acting on the normalised wave function $|\psi\rangle$, one obtains the local matrix element:
\begin{align}\label{eq:TMTH}
\langle U | \hat{H} | \psi \rangle
={}&-\frac{1}{g^2}\sum_{\mathbf{x},i,j}\mathrm{Tr}(U_{\mathbf{x},ij})\psi(U)
-\frac{g^2}{2}\sum_{A,\mathbf{x},i}(L^A_{\mathbf{x},i})^2\psi(U)
\nonumber\\
&-\frac{g^2\theta}{8\pi^2}\sum_{A,\mathbf{x},i,j,k}\epsilon_{ijk}
\mathrm{Tr}(T^A U_{\mathbf{x},jk}) L^A_{\mathbf{x},i}\psi(U)
\nonumber\\
&-\frac{g^2\theta^2}{128\pi^4}\sum_{A,\mathbf{x},i,j,k,j',k'}
\mathrm{Tr}(T^A\epsilon_{ijk}U_{\mathbf{x},jk})
\mathrm{Tr}(T^A\epsilon_{ij'k'}U_{\mathbf{x},j'k'}) \psi(U),
\end{align}
where the left Lie derivative is defined as
\begin{equation}
L^A_{\mathbf{x},i}\psi(U)
\equiv
\left.\frac{\partial}{\partial\epsilon}
\psi(\ldots,e^{i\epsilon T^A}U_{\mathbf{x},i},\ldots)\right|_{\epsilon=0}.
\label{eq:lie-deriv}
\end{equation} 
Note that the first line of \Cref{eq:TMTH} recovers the standard pure-gauge Kogut-Susskind Hamiltonian.

Alternatively, the lattice Hamiltonian can be obtained by directly discretising the continuum Hamiltonian with a $\theta$-term, as discussed in Ref.~\cite{Hidalgo:2026zsz}. Performing a Legendre transformation of the Lagrangian density gives:
\begin{align}
\hat{H}(\theta)
&=\int \mathrm{d}^3x\left[
\frac{g^2}{2}\left(\hat{E}-\frac{\theta}{8\pi^2}\hat{B}\right)^2
+\frac{1}{2g^2}\hat{B}^2
\right]\nonumber\\
&=\int \mathrm{d}^3x\left[
\frac{g^2}{2}\hat{E}^2
-\frac{\theta g^2}{8\pi^2}\hat{E}\cdot\hat{B}
+\left(\frac{1}{2g^2}+\frac{\theta^2g^2}{128\pi^4}\right)\hat{B}^2
\right].
\end{align}
Now, the origin of the different terms in \Cref{eq:TMTH} becomes clear: the terms linear and quadratic in $\theta$ correspond to the $ \hat{E}\cdot \hat{B}$ and $\hat{B}^2$ contributions, respectively. In the continuum, the $\theta^2$ contribution can be absorbed into the coefficient of the $\hat{B}^2$ term.

The Hamiltonian at $\theta=0$ is invariant under charge conjugation $\hat{\mathrm{C}}$ and parity $\hat{\mathrm{P}}$. Charge conjugation remains an exact symmetry for generic nonzero values of $\theta$, whereas $\hat{\mathrm{P}}$ and $\hat{\mathrm{CP}}$ are explicitly broken.  In the continuum, the $\hat{E} \cdot \hat{B}$ term is odd under $\hat{\mathrm{CP}}$, satisfying the relation $
\hat{\mathrm{CP}} \ (\hat{E} \cdot \hat{B})\  \hat{\mathrm{CP}} = -\hat{E}\cdot\hat{B}$.
This gives rise to the CP-violating contribution to the Hamiltonian at nonzero $\theta$. 
However, the discretisation in \Cref{eq:TMTH} does not preserve this property exactly at finite lattice spacing, and it is only recovered in the continuum limit. 
We therefore use a symmetric clover discretisation of the $\hat{E} \cdot \hat{B}$ term:
\begin{align}\label{eq:EBclover}
\int \mathrm{d}^3x\, \hat{E}\cdot\hat{B}
&= \sum_{A,\mathbf{x},i}\frac{1}{2}\Big( i L^A_{\mathbf{x},i} + i R^A_{\mathbf{x}-\hat{i},i}
\Big)\,\left( -\frac{i}{4}\sum_{j,k}\epsilon_{ijk}\,\mathrm{Tr}\big[T^A Q_{\mathbf{x},jk}\big] \right) + \mathcal{O}(a_s^2), 
\end{align}
where $Q_{\mathbf{x},jk} = U_{\mathbf{x},jk} + U_{\mathbf{x},k\,\overline{j}} + U_{\mathbf{x},\overline{j}\,\overline{k}} + U_{\mathbf{x},\overline{k}\,j}$
is the sum of the four equally oriented plaquettes in the $(j,k)$-plane based at $\mathbf{x}$, with $\overline{j},\overline{k}$ denoting steps in the $-j$ and $-k$ directions, respectively.
The right Lie derivative $R_{\mathbf{x},i}^A$ is defined analogously to $\eqref{eq:lie-deriv}$, with the group element multiplying the link variable from the right.
Each term pairs the clover at $\mathbf{x}$ with the electric field on an attached link, evaluated at the endpoint touching $\mathbf{x}$: the left derivative for an outgoing link and the right derivative for an incoming link.
A diagrammatic example of such a term is shown in the left panel of \Cref{fig:loops}.
This corresponds to a clover definition of the spatial plaquettes entering the topological charge operator. 
The resulting lattice Hamiltonian explicitly satisfies 
$\hat{\mathrm{CP}}\ \hat{H}(\theta) \ \hat{\mathrm{CP}} = \hat{H}(-\theta)$. 

\section{Neural-network architecture and algorithms}

\begin{figure}[t]
    \begin{center}
    
    \begin{minipage}[t]{0.36\textwidth}
    \begin{center}
    \begin{tikzpicture}[line width=1.5pt,line join=miter,line cap=butt,>=Triangle,baseline=+1cm]
    \draw (-1.2,0) -- (0,0);
    \fill (0,0) circle (0.1);
    
    \coordinate (A) at (0.08,0.05);
    \coordinate (B) at (0.58,0.55);
    \coordinate (C) at (0.58,1.63);
    \coordinate (D) at (0.08,1.13);
    \coordinate (Ap) at (0.08,0.15);
    \draw (A) -- (B) -- (C) -- (D);
    \draw[-{Triangle[length=4pt,width=4pt]}] (D) -- (Ap);
    
    \coordinate (A) at (-0.05,0.05);
    \coordinate (B) at (-0.05,1.0);
    \coordinate (C) at (-0.6,0.45);
    \coordinate (D) at (-0.6,-0.45);
    \coordinate (Ap) at (-0.18,-0.05);
    \draw[draw=white,line width=3pt] (C) -- (D);
    \draw (A) -- (B) -- (C) -- (D);
    \draw[-{Triangle[length=4pt,width=4pt]}] (D) -- (Ap);
    
    \coordinate (A) at (-0.05,-0.05);
    \coordinate (B) at (-0.6,-0.6);
    \coordinate (C) at (-0.6,-1.6);
    \coordinate (D) at (-0.05,-1.05);
    \coordinate (Ap) at (-0.05,-0.2);
    \draw (A) -- (B) -- (C) -- (D);
    \draw[-{Triangle[length=4pt,width=4pt]}] (D) -- (Ap);
    
    \coordinate (A) at (0.08,0);
    \coordinate (B) at (0.08,-0.92);
    \coordinate (C) at (0.58,-0.42);
    \coordinate (D) at (0.6,0.4);
    \coordinate (Ap) at (0.1,-0.1);
    \draw (A) -- (B) -- (C) -- (D);
    \draw[-{Triangle[length=4pt,width=4pt]}] (D) -- (Ap);
    
    \coordinate (X) at (-1.4,-1.4);
    \fill (X) circle (0.06);
    \draw[-{Triangle[length=4pt,width=4pt]}] (X) -- ++(0.45,0.45);
    \draw[-{Triangle[length=4pt,width=4pt]}] (X) -- ++(0.0,0.7);
    \draw[-{Triangle[length=4pt,width=4pt]}] (X) -- ++(-0.6,0.0);
    \node at ($(X)+(0.5,0.1)$) {$\hat{k}$};
    \node at ($(X)+(-0.2,0.7)$) {$\hat{j}$};
    \node at ($(X)+(-0.8,0.0)$) {$\hat{i}$};
    \end{tikzpicture}
    \end{center}
    \end{minipage}
    \hfill
    \begin{minipage}[t]{0.60\textwidth}
    \begin{center}
    
    \begin{tikzpicture}[line width=1.5pt,line join=miter,line cap=butt,baseline=(current bounding box.center)]
        \draw (0,0) -- (0.5,0.5) -- (-0.5,0.5) -- (-1.0,0) -- (0,0);
        \fill (0,0) circle (0.075);
        \node at (0,1) {$(a)$};
    \end{tikzpicture}
    \hspace{0.15cm}
    \begin{tikzpicture}[line width=1.5pt,line join=miter,line cap=butt,baseline=(current bounding box.center)]
        \coordinate (A) at (0,0);
        \coordinate (B) at (0.5,0.5);
        \coordinate (C) at (-0.5,0.5);
        \coordinate (D) at (-0.9,0.1);
        \coordinate (Ap) at (-0.05,0.1);
        \coordinate (Bp) at (0.45,0.6);
        \coordinate (Cp) at (-0.55,0.6);
        \coordinate (Dp) at (-1.15,0.0);
        \draw (A) -- (B) -- (C) -- (D) -- (Ap);
        \draw[draw=white,line width=3pt] (Ap) -- (Bp);
        \draw (Ap) -- (Bp) -- (Cp) -- (Dp) -- (A);
        \fill (0,0) circle (0.075);
        \node at (0,1) {$(b)$};
    \end{tikzpicture}
    \hspace{0.15cm}
    \begin{tikzpicture}[line width=1.5pt,line join=miter,line cap=butt,baseline=(current bounding box.center)]
        \draw (0,0) -- (0.5,0.5) -- (-1.0,0.5) -- (-1.5,0) -- (0,0);
        \fill (0,0) circle (0.075);
        \node at (-0.3,1) {$(c)$};
    \end{tikzpicture}
    \hspace{0.15cm}
    \begin{tikzpicture}[line width=1.5pt,line join=miter,line cap=butt,baseline=(current bounding box.center)]
        \draw
            (0,0)
            -- (0.5,0.5)
            -- (-0.5,0.5)
            -- (-1.0,0)
            -- (-2.0,0)
            -- (-1.5,0.5)
            -- (-0.65,0.5)
            -- (-0.83,0)
            -- (0,0);
        \draw[draw=white,line width=3pt] (-0.5,0.5) -- (-1.0,0);
        \draw (-0.5,0.5) -- (-1.0,0);
        \fill (0,0) circle (0.075);
        \node at (-0.5,1) {$(d)$};
    \end{tikzpicture}
    
    \vspace{0.35cm}
    
    \begin{tikzpicture}[line width=1.5pt,line join=miter,line cap=butt,baseline=(current bounding box.center),scale=1.05]
        \coordinate (A) at (0,0);
        \coordinate (B) at (0.5,0.5);
        \coordinate (C) at (-0.5,0.5);
        \coordinate (D) at (-0.5,1.5);
        \coordinate (E) at (-1.0,1.0);
        \coordinate (F) at (-1.0,0.0);
        \draw (A) -- (B) -- (C) -- (D) -- (E) -- (F) -- (A);
        \fill (0,0) circle (0.075);
        \node at (0,1) {$(e)$};
    \end{tikzpicture}
    \hspace{0.35cm}
    \begin{tikzpicture}[line width=1.5pt,line join=miter,line cap=butt,baseline=(current bounding box.center),scale=1.05]
        \coordinate (A) at (0,0);
        \coordinate (B) at (0.5,0.5);
        \coordinate (C) at (-0.3,0.5);
        \coordinate (Cp) at (-0.5,0.5);
        \coordinate (D) at (-0.5,1.5);
        \coordinate (E) at (-1.0,1.0);
        \coordinate (F) at (-1.0,0.0);
        \coordinate (Fp) at (-0.8,0.0);
        \draw (A) -- (B) -- (C) -- (F) -- (E) -- (D) -- (Cp);
        \draw[draw=white,line width=3pt] (Cp) -- (Fp);
        \draw (Cp) -- (Fp) -- (A);
        \fill (0,0) circle (0.075);
        \node at (0,1) {$(f)$};
    \end{tikzpicture}
    \hspace{0.35cm}
    \begin{tikzpicture}[line width=1.5pt,line join=miter,line cap=butt,baseline=(current bounding box.center),scale=1.05]
        \coordinate (A) at (0,0);
        \coordinate (B) at (0.5,0.5);
        \coordinate (C) at (-0.5,0.5);
        \coordinate (D) at (-0.5,1.5);
        \coordinate (E) at (-1.5,1.5);
        \coordinate (F) at (-1.5,0.5);
        \coordinate (G) at (-2.0,0.0);
        \coordinate (H) at (-1.0,0.0);
        \draw (A) -- (B) -- (C) -- (D) -- (E) -- (F) -- (G) -- (H) -- (A);
        \fill (0,0) circle (0.075);
        \node at (0,1) {$(g)$};
    \end{tikzpicture}
    
    \end{center}
    \end{minipage}
    
    \caption{\textit{(Left)} Clover discretisation of the $\hat{E} \cdot \hat{B}$ term associated with a lattice edge. The electric field $\hat{E}$ is inserted on the endpoint of the edge, whereas the magnetic field $\hat{B}$ is obtained by averaging over the four plaquettes making up the clover. \textit{(Right)} Types of loops used to construct gauge-invariant features for the neural-network ans\"atze.}\label{fig:loops}
    \end{center}
    \end{figure}
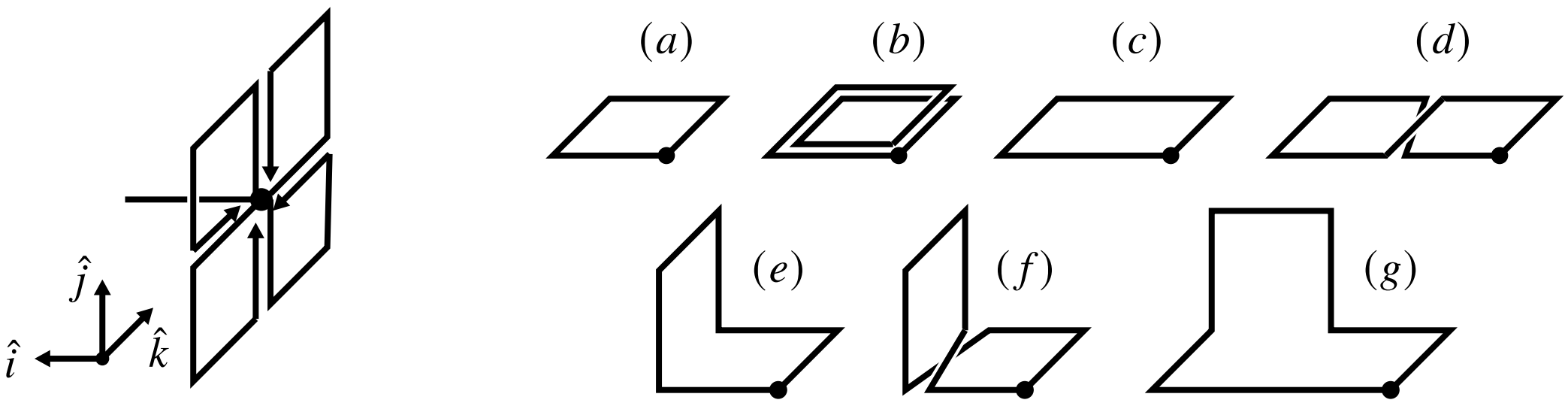

\noindent In this work, the variational wave function over continuous $\mathrm{SU}(3)$ gauge-field configurations is represented as a gauge-invariant neural-network quantum state $\psi_\alpha(U)$, where $\alpha$ denotes the variational parameters. 
The wave function is optimised using variational Monte Carlo (VMC), in which expectation values of operators $\hat{\mathcal{O}}$ are estimated stochastically using the identity:
\begin{equation}
\frac{\langle \psi_\alpha | \hat{\mathcal{O}} | \psi_\alpha \rangle}
{\langle \psi_\alpha | \psi_\alpha \rangle}
=
\mathbb{E}_{U\sim |\psi_\alpha(U)|^2}
\left[
\frac{\langle U | \hat{\mathcal{O}} | \psi_\alpha \rangle}
{\langle U | \psi_\alpha \rangle}
\right].
\end{equation}
We sample the $\mathrm{SU}(3)$ configurations with probability density proportional to $|\psi_\alpha(U)|^2$ using hybrid Monte Carlo
(HMC)~\cite{Duane:1987de}. The variational parameters are optimised using stochastic reconfiguration (SR)~\cite{Sorella:1998sr}, a natural-gradient method that approximately follows imaginary-time evolution within the variational manifold.

An additional advantage of VMC is that the standard deviation of the energy, $\sigma_\alpha$, bounds the distance from $E_\alpha$ to the nearest eigenvalue. In particular, at least one energy eigenvalue lies
in the interval
\begin{equation}
E \in [E_\alpha-\sigma_\alpha,E_\alpha+\sigma_\alpha], 
\qquad E_\alpha := \frac{\langle \psi_\alpha | \hat{H} | \psi_\alpha \rangle}{\langle \psi_\alpha | \psi_\alpha \rangle},
\qquad \sigma_\alpha^2 := \frac{\langle \psi_\alpha | (\hat{H}-E_\alpha)^2 | \psi_\alpha \rangle}{\langle \psi_\alpha | \psi_\alpha \rangle}.
\end{equation}
With increasingly expressive variational ans\"atze, the optimised wave function can approach an exact eigenstate and $\sigma_\alpha$ can be driven towards zero. 
The interval need \textit{not} contain the ground-state energy of the relevant symmetry sector. If it does, the variational principle narrows the interval to $[E_\alpha - \sigma_\alpha, E_\alpha]$. One can check the consistency of this assumption by optimising different ans\"atze and performing a
zero-variance extrapolation~\cite{Wu:2023fgp}, as we demonstrate for the vacuum sector in \Cref{fig:groundstate}. In practice, both $E_\alpha$ and $\sigma_\alpha$ are estimated stochastically, and the resulting bounds are subject to statistical uncertainties. 

Note that gauge invariance is \textit{strictly} required for the variational state to lie in the physical Hilbert space.
Other symmetries may be imposed to restrict the optimisation to a desired symmetry sector and improve efficiency, or left to emerge during training.
We exploit translational invariance and, in Ans\"atze 1 and 2, cubic rotational symmetry to reduce the variational search space.
At $\theta=0$, definite parity and charge-conjugation eigenvalues $P,C$ can also be imposed by projection. The unnormalised projected wave function is
\begin{equation}
\psi_\alpha^{PC}(U) = \psi_\alpha(U)  + P \psi_\alpha(\hat{\mathrm{P}}U) + C \psi_\alpha(\hat{\mathrm{C}}U) + CP \psi_\alpha(\hat{\mathrm{CP}}U).
\end{equation}
If the lowest state in a given symmetry sector is a single glueball at rest, its energy relative to the vacuum approaches the glueball mass in the infinite-volume limit.

These symmetry considerations guide the construction of our neural-network architecture, which is similar to what was presented in Ref.~\cite{Nagai:2021bhh}. 
Depending on the ansatz, the gauge field is first processed by gauge-equivariant layers that combine links with neighbouring staples using coefficients generated from local, real-valued gauge-invariant loop features. The resulting matrix-valued features transform like the original links. Stacking these layers increases the receptive field while preserving gauge covariance, allowing information from progressively larger spatial neighbourhoods to reach the gauge-invariant readout. This represents increasingly extended gauge structures without explicitly enumerating a large fixed library of Wilson loops.

Gauge-invariant local features are subsequently constructed at each vertex by closing paths and taking traces, reducing the matrix-valued gauge information to scalar features including real and imaginary parts of loop traces. 
The loops used are shown in the right panel of \Cref{fig:loops}. 
Rotational invariance of the local features can be imposed at this stage by averaging each loop over its orbit under the cubic rotation group at each vertex. These features are passed through a dense embedding layer, followed by periodic convolutional neural network (CNN) layers with $3\times 3 \times 3$ kernels and globally averaged over the lattice. A final dense layer parametrises the log amplitude of the wave function and, at nonzero $\theta$, its phase. At $\theta=0$, we restrict the wave function to be real. 

We consider three variants of this architecture: 
\begin{itemize}
    \item[(1)] \textit{No gauge-equivariant layers, rotational projection.} Gauge-invariant loop features $(a,b,c,e,g)$ of \Cref{fig:loops} are constructed directly from the original gauge field and rotationally projected at each vertex before being passed to the CNN.
    \item[(2)] \textit{Gauge-equivariant layers, rotational projection.} The gauge field is first processed by $n=0,1,2,3$ gauge-equivariant layers. Gauge-invariant loop features $(a,b,c,d,e)$ are then constructed and rotationally projected at each vertex before being passed to the CNN. 
    \item[(3)] \textit{Gauge-equivariant layers, no rotational projection.} The gauge field is first processed by $n=0,1,2,3$ gauge-equivariant layers. Orientation-resolved gauge-invariant loop features $(a,b,c,d,e)$ are then constructed at each vertex and passed directly to the CNN. 
\end{itemize}

\section{Results}
\subsection{The vacuum energy density of the Kogut-Susskind Hamiltonian at $\theta=0$}

\begin{figure}[t]
    \centering
    \includegraphics[width=0.95\linewidth]{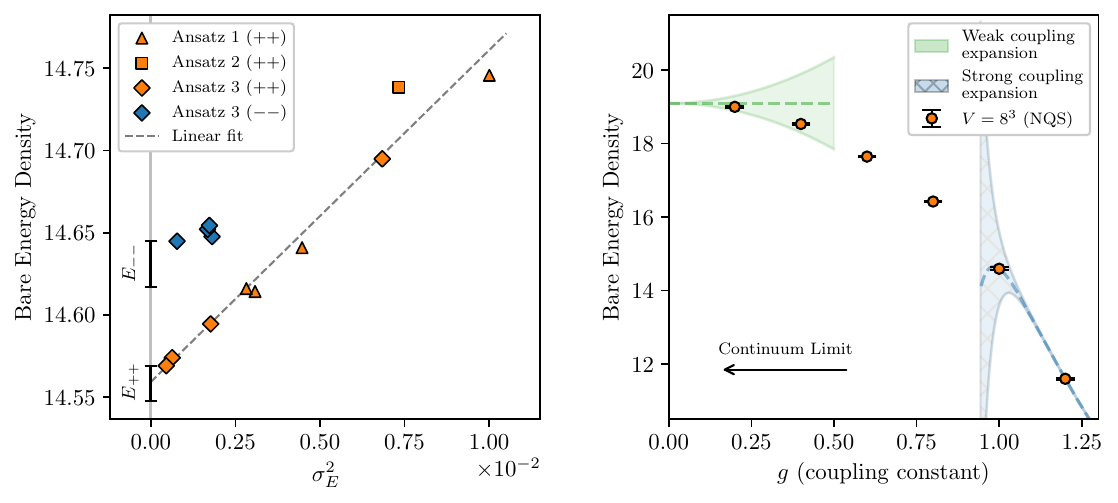}
    \caption{\textit{(Left)} Variational energy density
    $E_\alpha/V$ as a function of the variance
    $\sigma_E^2=\sigma_\alpha^2/V^2$.
    Different ans\"atze on a $V = 4^3$ lattice at $g = 1$
    are shown in the $(P,C) = (+1,+1)$ and $(P,C) = (-1,-1)$
    symmetry channels. A linear variance extrapolation is shown
    by a grey dashed line for the $(P,C) = (+1,+1)$ points.
    The black bars show the interval
    $[(E_\alpha-\sigma_\alpha)/V,\,E_\alpha/V]$ for the
    lowest-energy ansatz in each sector (see Sec.~3).
    \textit{(Right)} Vacuum energy density obtained with NQS
    for $V = 8^3$ lattices from strong to weak coupling.
    The shaded regions indicate the expected behaviour of the
    weak- and strong-coupling expansions. Their widths indicate
    an estimate of the perturbative uncertainty.}
    \label{fig:groundstate}
\end{figure}

We first benchmark the NQS representation of the $3+1$d $\mathrm{SU}(3)$ Kogut-Susskind ground state against known results in the weak- and strong-coupling limits. 
The left panel of Fig.~\ref{fig:groundstate} shows the optimised energy densities $E_\alpha/V$ of various ans\"atze plotted against the corresponding variances $\sigma_\alpha^2/V^2$. The orange points correspond to ans\"atze trained in the ground-state sector $(P,C) = (+1,+1)$, while the blue points correspond to ans\"atze trained in the $(P,C) = (-1,-1)$ sector. For the $(P,C) = (+1,+1)$ points, the variational energy density decreases approximately linearly with decreasing variance, consistent with convergence towards the exact ground state as $\sigma_\alpha^2 \to 0$. The black bars indicate the interval $[(E_\alpha-\sigma_\alpha)/V,\,E_\alpha/V]$ for the lowest-energy ansatz in each sector
(see Sec.~3). We estimate the excitation energy of a glueball candidate on the $4^3$ lattice as $V$ times the difference between the two variational energy densities.

The finite-volume ground-state energy density in the weak-coupling
limit $g \to 0$ is~\cite{Hofsass:1982vd}:
\begin{equation}\label{eq:zpe}
\lim_{g \to 0_+}\frac{E_0}{L^3}= \frac{8\sqrt{2}}{L^3}
\sum_{k_1,k_2,k_3} \left[3-\sum_{i=1}^3\cos(k_i)\right]^{1/2},
\end{equation}
where each momentum component $k_i$ is summed over $\{2\pi n/L\}_{n=0}^{L-1}$, and a constant energy shift given by replacing $-\mathrm{Tr}(U_{\mathbf{x},ij})$ with $3 - \mathrm{Tr}(U_{\mathbf{x},ij})$ in \Cref{eq:TMTH} is applied. 
In the strong-coupling limit, the vacuum energy density is known through $O(g^{-30})$~\cite{HAMER1986553}. 
The right panel of Fig.~\ref{fig:groundstate} compares the best achieved NQS vacuum energy density on a $V=8^3$ lattice for a wide range of couplings $g$ with the known weak- and strong-coupling results. 
The NQS smoothly interpolates between the two regimes, approaching the corresponding results in both limits. 
Importantly, the same variational framework provides a continuous description across the intermediate-coupling region.  

\begin{figure}[t]
    \centering
    \includegraphics[width=0.55\linewidth]{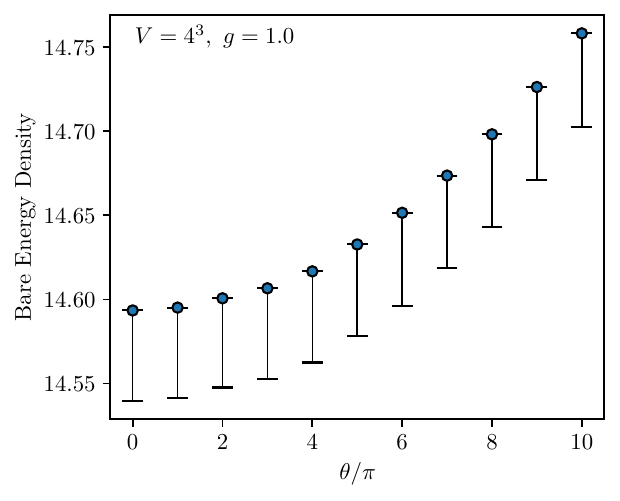}
    \caption{$\theta$-dependence of the vacuum energy density, computed using Ansatz 3 with $n = 1$ gauge-equivariant layer (76,494 parameters), optimised at $\theta = 0$ and then reoptimised at each
    successive value of $\theta$ using the previous parameters as a starting point. Bars show the interval $[(E_\alpha-\sigma_\alpha)/V,\,E_\alpha/V]$.}    
    \label{fig:L4_theta}
\end{figure}

\subsection{Finite $\theta$}

By minimising the energy density at finite $\theta$, we map out the $\theta$-dependence of the vacuum energy density as shown in \Cref{fig:L4_theta} for a $4^3$ lattice at $g = 1.0$. 
The current results, which extend to $\theta=10\pi$, do not exhibit the expected $2\pi$-periodicity. At finite lattice spacing, the lattice $\theta$-term
used here does not couple to an integer-valued topological charge and is subject to multiplicative renormalisation, as is known from Euclidean lattice QCD
studies~\cite{Bonanno:2025wcv}. For the discretisation employed here, periodicity is therefore expected to be recovered only in the continuum limit, although these discretisation effects could also be mitigated by further improvement of the lattice $\theta$-term. Finite-volume effects and limitations in the expressivity of the variational ansatz at nonzero $\theta$ may influence the observed energy dependence as well. 

Once the scale is set, for example using a glueball mass or the string tension, we can compare the expansion coefficients of the vacuum energy density about $\theta = 0$ with those obtained from Euclidean lattice
simulations of pure $\mathrm{SU}(3)$ Yang--Mills theory. Given the control afforded by variance extrapolation and the accurate representation of the ground-state energy over a wide range of couplings, both demonstrated in \Cref{fig:groundstate}, we expect a systematically controlled continuum extrapolation to be feasible. Disentangling the effects discussed above and performing such a continuum extrapolation are the subjects of ongoing work.

\section*{Acknowledgments}

\noindent
J.~L. would like to acknowledge helpful discussions with Robert Perry.
This research is supported by the U.S. Department of Energy, Office of Science, Office of Nuclear Physics, under Contract No.~DE-AC02-06CH11357.
J.~K. and A.~L. acknowledge support from the DOE Early Career Award No.~ANL~PRJ1008597,
and J.~L. and Y.~Z. acknowledge support from the DOE Early Career Award No.~DE-SCL0000017.
A.~L. also acknowledges support from Grant PID2023-147458NB-C21, funded by MCIN/AEI/10.13039/501100011033 and by the European Union.
This research used resources of the Laboratory Computing Resource Center at Argonne National Laboratory.

\bibliographystyle{jhep}
\bibliography{main.bib}

\end{document}